\documentclass[11pt]{article}
\usepackage[utf8]{inputenc}
\usepackage[dvipsnames]{xcolor}
\usepackage{placeins}
\usepackage{multirow}
\usepackage[margin=1.125in]{geometry}
\usepackage[dvipsnames]{xcolor}
\usepackage[normalem]{ulem}
\definecolor{DarkGreen}{rgb}{0.1,0.5,0.1}
\definecolor{DarkRed}{rgb}{0.5,0.1,0.1}
\definecolor{DarkBlue}{rgb}{0.1,0.1,0.5}

\usepackage{mleftright}

\usepackage[small]{caption}
\usepackage{subcaption}
\usepackage[pdftex]{hyperref}
\hypersetup{
    unicode=false,          
    pdftoolbar=true,        
    pdfmenubar=true,        
    pdffitwindow=false,      
    pdfnewwindow=true,      
    colorlinks=true,       
    linkcolor=DarkBlue,          
    citecolor=DarkGreen,        
    filecolor=DarkGreen,      
    urlcolor=DarkBlue,          
    pdftitle={List decoding binary LDPC codes up to capacity in subexponential time},
    pdfauthor={Shashwat Silas},
}
\usepackage{amssymb,amsmath,amsthm,amsfonts,enumitem, dsfont}
\usepackage{fullpage,comment,mathtools}
\usepackage{mathrsfs}
\usepackage{tikz}
\usepackage{pgfplots}
\pgfplotsset{compat=1.14}
\usetikzlibrary{arrows,decorations.pathreplacing,decorations.pathmorphing,decorations.shapes,snakes,patterns,positioning}
\usepackage[ruled,linesnumbered]{algorithm2e}
\usepackage{thm-restate}
\mathtoolsset{showonlyrefs}

\newcommand{\bits}{\left\{0,1\right\}}

\newcommand{\cC}{\ensuremath{\mathcal{C}}}

\renewcommand{\L}{\ensuremath{\mathcal{L}}}

\newcommand{\Z}{{\mathbb Z}}

\newcommand{\F}{{\mathbb F}}

\newcommand{\ceil}[1]{\left\lceil {#1}\right\rceil}
\newcommand{\floor}[1]{\left\lfloor {#1}\right\rfloor}

\newcommand{\inset}[1]{\left\{#1\right\}}

\newcommand{\inparen}[1]{\left(#1\right)}

\newcommand{\suchthat}{\,:\,}

\newcommand{\poly}{\mathrm{poly}}

\newcommand{\dist}{\ensuremath{\operatorname{dist}}}

\newcommand{\eps}{\varepsilon}
\renewcommand{\epsilon}{\varepsilon}

\definecolor{brightpink}{rgb}{1.0, 0.0, 0.5}
\definecolor{byzantine}{rgb}{0.74, 0.2, 0.64}
\definecolor{byzantium}{rgb}{0.44, 0.16, 0.39}

\newcommand{\wt}[1]{\mathrm{wt}\mleft(#1\mright)}

\theoremstyle{plain}
\declaretheorem[name=Theorem,numberwithin=section]{theorem}
\declaretheorem[name=Lemma,sibling=theorem]{lemma}

\newtheorem*{lemma*}{Lemma}
\newtheorem*{theorem*}{Theorem}

\newtheorem{corollary}[theorem]{Corollary}

\newtheorem*{question*}{Question}

\title{List decoding binary LDPC codes up to capacity\\ in subexponential time}
\date{}

\author{Shashwat Silas\\[2pt]  \small\texttt{shashwat@alumni.stanford.edu}}

\let\oldthebibliography\thebibliography
\renewcommand{\thebibliography}[1]{\oldthebibliography{#1}\setlength{\itemsep}{4.5pt}\setlength{\parskip}{0pt}}
\begin{document}
\maketitle

\begin{abstract}
\noindent
We show that Gallager's LDPC codes can be list decoded up to capacity in $2^{O(n/\sqrt{\log n})}$ time. In fact, any binary code whose parity checks have at most $(\log n)^{O(1)}$ ones can be list decoded in $(L+1)\cdot2^{O(n(\log\log n)^2/\sqrt{\log n})}$ time, where $L$ is the list size. To the best of our knowledge, this is the first algorithm to list decode any binary code up to capacity in $2^{o(n)}$ time. Our algorithm reduces list decoding to finding the number of common zeros of $O(n)$ sparse polynomials of degree two in $O(n)$ variables over $\F_2$, which can be found in subexponential time with the counting techniques developed in OpenAI's recent proof that the Exponential Time Hypothesis is false. For codes with sparse parity checks or sparse generators and rate less than $1-h_2(p)$, where $p<\frac12$ is a constant, we can also determine in $2^{o(n)}$ time whether a word is within distance $pn$ of the code. Thus, we show subexponential time algorithms for syndrome decoding of LDPC codes and for learning sparse parities with constant noise.
\end{abstract}

\section{Introduction}\label{sec:intro}
In this note, we show that recent  techniques developed by OpenAI and Anthropic \cite{OAI26,Cla26} imply faster algorithms for list decoding binary codes up to capacity than were previously known. List decoding has been extensively studied in both combinatorial and algorithmic settings, and finding efficient decoders up to capacity for binary codes is a central problem in the field \cite{Gur06}. While several binary codes are known to achieve list-decoding capacity, to the best of our knowledge, there is no known decoding algorithm for binary codes up to capacity which runs in $2^{o(n)}$ time.

We show that any binary code with sparse parity checks can be list decoded in $(L+1)\cdot2^{o(n)}$ time, where $L$ is the list size. Since random LDPC codes are both sparse and capacity-achieving \cite{MRRSW}, they can be list decoded up to capacity in subexponential time. Along the way, we also get $2^{o(n)}$ time algorithms for syndrome decoding of LDPC codes and for learning sparse parities with constant noise (sparse LPN) (Corollary~\ref{cor:search}).

Our algorithm for list decoding is quite simple. For an LDPC code, the condition that $x$ is a codeword is a set of sparse linear equations. With $O(n)$ new variables, the condition $\dist(x,y)=w$ can also be written with sparse polynomials of degree $2$ (Lemma~\ref{lem:distance}). Thus, the codewords at distance $w$ from $y$ are in bijection with the common zeros of $O(n)$ sparse polynomials. The number of these zeros can be found in $2^{o(n)}$ time with the recent algorithm in \cite{OAI26}. By also fixing coordinates of $x$, we can then find the list one coordinate at a time.

\subsection{Our results}
Throughout, we let $\sigma(n):=n(\log\log n)^2/\sqrt{\log n}$ and $h_2$ be the binary entropy function. We say that $\cC\le\F_2^n$ is \emph{$(\rho,L)$-list-decodable} when $|\L(y,\rho n)|\le L$ for all $y\in\F_2^n$, where $\L(y,r):=\inset{c\in\cC\suchthat\dist(c,y)\le r}$ and $\dist$ is the Hamming distance, and that a code of rate $1-h_2(\rho)-\eps$ achieves capacity if it is $(\rho,L)$-list-decodable with $L$ independent of $n$.

\begin{theorem}\label{thm:main}
Let $s,d\ge1$ be constants, and suppose that $\cC\le\F_2^n$ is the kernel of a matrix $H\in\F_2^{m\times n}$ with $m\le n$. There is an algorithm that, given $H$, $y\in\F_2^n$ and $r\le n$, can find $\L(y,r)$. If every row of $H$ has at most $s$ ones, the algorithm runs in $\inparen{|\L(y,r)|+1}\cdot2^{O_s(n/\sqrt{\log n})}$ time. If every row of $H$ has at most $(\log n)^d$ ones, it runs in $\inparen{|\L(y,r)|+1}\cdot2^{O_d(\sigma(n))}$ time.
\end{theorem}

The random LDPC codes introduced in \cite{Gal62} have only a constant number of ones in each row, and they are known to achieve capacity \cite{MRRSW}. For these codes Theorem~\ref{thm:main} gives the following.

\begin{corollary}\label{cor:ldpc}
For any $\rho\in\inparen{0,\frac12}$ and $\eps>0$, there is $s_0$ so that the following holds for every odd $s\ge s_0$. With probability $1-o(1)$, the random LDPC code $\cC$ of rate $1-h_2(\rho)-\eps$ whose parity checks have $s$ ones satisfies $|\L(y,\rho n)|\le h_2(\rho)/\eps+1$ for all $y\in\F_2^n$, and there is an algorithm that can find $\L(y,\rho n)$ in $2^{O_s(n/\sqrt{\log n})}$ time.
\end{corollary}

Theorem~\ref{thm:main} also holds for codes with sparse generators (Theorem~\ref{thm:generator}), and for the decision version of decoding we do not need the list (Theorem~\ref{thm:count-dist}). These give the following.

\begin{corollary}\label{cor:decision}
Let $s\ge1$, $p\in\inparen{0,\frac12}$ and $R<1-h_2(p)$ be constants, and suppose that $\cC\le\F_2^n$ has dimension at most $Rn$ and is the kernel of a matrix $H\in\F_2^{m\times n}$ with $m\le n$ or the image of a matrix $A\in\F_2^{n\times k}$ with $k\le n$, and that every row of the matrix has at most $s$ ones. There is an algorithm that, given the matrix and $y\in\F_2^n$, can determine whether $\dist(y,\cC)\le pn$ in $2^{O_s(n/\sqrt{\log n})}$ time. If $y$ is uniform, then $\dist(y,\cC)>pn$ with probability at least $1-2^{-(1-h_2(p)-R)n}$.
\end{corollary}

In particular, this gives  $2^{o(n)}$ time algorithms for the decision versions of sparse LPN with constant noise and of syndrome decoding of LDPC codes. Note that when $s$ is a constant, Theorems~\ref{thm:main}, \ref{thm:count-dist} and~\ref{thm:generator} also hold over any field of constant size $q$, and we work over $\F_2$ only for simplicity.

\subsection{Related work}
\paragraph{List decoding.} List decoding was introduced by Elias and Wozencraft \cite{Elias57,Wozencraft58}. It is well known \cite{ZP81,Elias91} that for any $\rho\in\inparen{0,\frac12}$ and $\eps>0$ there are binary codes of rate $1-h_2(\rho)-\eps$ that are $(\rho,1/\eps)$-list-decodable. Moreover, a long line of work has shown that random linear binary codes of this rate are $(\rho,h_2(\rho)/\eps + 1)$-list-decodable with high probability \cite{GHSZ02,GHK11,LW18,GLMRSW20,Sil26}.

\paragraph{Algorithmic list decoding up to capacity (for large alphabets).} Over large alphabets, the first efficient list decoding algorithms were given for Reed--Solomon codes in \cite{Sud97,GS99}, and the algorithm in \cite{GS99} decodes up to the Johnson bound. Building on the work of Parvaresh and Vardy \cite{PV05}, Guruswami and Rudra \cite{GR08b} showed that folded Reed--Solomon codes can be list decoded up to capacity in polynomial time. Random Reed--Solomon codes are known to achieve capacity \cite{BGM23,GZ23,AGL24}, and recently it has been shown that Reed--Solomon codes over prime fields of linear size can be list decoded up to capacity in polynomial time \cite{BCPZZ26,Jer26}.

\paragraph{Binary codes.} There are many well-known examples of binary codes that achieve capacity: random linear codes \cite{ZP81,GHK11}, random LDPC codes \cite{MRRSW}, codes obtained from a folded Reed--Solomon code and random inner codes \cite{GR08}, and punctured low-bias codes \cite{GM22}. Random binary LDPC codes and expander codes can also be uniquely decoded efficiently from a small constant fraction of errors \cite{Gal62,ZP75,SS96,Zem01}. However, the best known polynomial time list decoding algorithms for binary codes only reach the Blokh--Zyablov bound \cite{GR09}, which is strictly below capacity. Recently, it was shown in \cite{Bha26} that codes with sparse parity checks can be maximum likelihood decoded on the binary symmetric channel in $2^{o(n)}$ time, which also follows from our Theorems~\ref{thm:main} and~\ref{thm:count-dist}.

\paragraph{Cryptography.} The hardness of decoding binary codes is also the basis of code-based cryptography. In syndrome decoding, we are given a parity-check matrix $H\in\F_2^{m\times n}$ with $m<n$ and the syndrome $z=He$ of a word $e\in\F_2^n$ of weight $\floor{pn}$, where $p<\frac12$ is a constant with $h_2(p)<m/n$. The system $He=z$ has at least $2^{n-m}$ solutions, and we must find one of weight at most $\floor{pn}$. In learning parity with noise (LPN), we are given a generator matrix $A\in\F_2^{n\times k}$ and a word $y=Au+e$, where $u\in\F_2^k$ is uniform, $e$ has weight $\floor{pn}$ and $k<(1-h_2(p))n$, and we must find some $u'$ with $\dist(Au',y)\le\floor{pn}$. For a random $H$ or a random $A$, both problems are decoding a random linear code, which is the basis of McEliece's cryptosystem \cite{McE78}, and when the rate is a constant there is no known algorithm for them that runs in $2^{o(n)}$ time.

Several newer constructions use a sparse matrix instead, since multiplying by a sparse matrix takes linear time \cite{ABW10,BCMRS25}. With a parity-check matrix whose rows have a constant number of ones, this is syndrome decoding of LDPC codes, and with a generator matrix whose rows have a constant number of ones, it is sparse LPN, introduced in \cite{Ale03}. It was conjectured in \cite{Ale03} that for $n=O(k)$ there is no polynomial time algorithm for sparse LPN, and there is no known algorithm that runs in $2^{o(k)}$ time.

\subsection{Overview}
Our main tool is the recent algorithm in \cite{OAI26}, which can find the number of common zeros of $O(n)$ sparse polynomials of degree $2$ over $\F_2$ in $O(n)$ variables in $2^{o(n)}$ time (Theorems~\ref{thm:count} and~\ref{thm:cnf}). To apply it in our setting, we express the condition that $x$ is a codeword at distance $w$ from $y$ with sparse polynomials and only $O(n)$ new variables.

Since the parity checks are sparse, the condition $Hx=0$ consists of $m$ linear equations, each with at most $(\log n)^d$ terms, and so it needs no new variables. On the other hand, the distance $\dist(x,y)=\sum_j(x_j+y_j\bmod 2)$ is a sum over $\Z$ of $n$ terms, and so it is not given by sparse polynomials over $\F_2$. To write it with sparse polynomials, we add three terms at a time. For $g_1,g_2,g_3\in\bits$, the new variables $v=g_1+g_2+g_3\bmod 2$ and $v'=g_1g_2+g_2g_3+g_1g_3\bmod 2$ satisfy
\[
g_1+g_2+g_3=v+2v'\qquad\text{over }\Z.
\]
Using this identity at most $n-1$ times, we can write the distance in base $2$ with at most $2n$ new variables, each determined by a polynomial of degree $2$ with at most $13$ terms (Lemma~\ref{lem:distance}). Thus, the number of codewords at distance $w$ from $y$ is the number of common zeros of $O(n)$ sparse polynomials in $O(n)$ variables, and we can find it in $2^{o(n)}$ time.

We find the list one coordinate at a time. The condition that the first $i$ coordinates of $x$ are $b\in\F_2^i$ consists of $i$ more linear equations, and so we can also find the number of codewords at distance $w$ from $y$ whose first $i$ coordinates are $b$. For each $w\le r$, we need this number for at most $2n(|\L(y,r)|+1)$ choices of $b$ (see the proof of Theorem~\ref{thm:main}).

\subsection{Open problems}
\paragraph{Faster algorithms for LDPC codes?} Our algorithm only uses two properties of random LDPC codes: their parity checks are sparse, and their lists are small. Can other properties like their structure be used to list decode them up to capacity in $2^{n^{1-\Omega(1)}}$ time, or even in polynomial time?
\paragraph{Other ensembles?} Are there other binary codes, and in particular explicit ones, that achieve capacity and have sparse parity checks? By Theorem~\ref{thm:main}, any such code can be list decoded up to capacity in $2^{o(n)}$ time.

\section{Preliminaries}\label{sec:prelims}
\subsection{Random LDPC codes}
We study the binary Gallager ensemble \cite{Gal62}, as defined in \cite{MRRSW,Sil26}. Let $R$ be a rate and $s$ an odd integer, put $t:=\floor{(1-R)s}$, and assume that $s\mid n$. For $i=1,\dots,t$, we independently choose a uniformly random partition of $[n]$ into $n/s$ blocks of size $s$, and let the rows of $H_i\in\F_2^{(n/s)\times n}$ be the indicator vectors of its blocks. The rows of $H$ are the rows of $H_1,\dots,H_t$, and so $H$ has $tn/s\le(1-R)n$ rows, each with exactly $s$ ones. The random LDPC code with sparsity $s$ and rate $R$ is the kernel of $H$. Its rate is at least $R$.

\begin{theorem}[{\cite{MRRSW,GLMRSW20}}]\label{thm:ldpc}
For any $\rho\in\inparen{0,\frac12}$ and $\eps>0$, there is $s_0$ so that the following holds for every odd $s\ge s_0$. With probability $1-o(1)$, the random LDPC code $\cC$ with sparsity $s$ and rate $1-h_2(\rho)-\eps$ satisfies $|\L(y,\rho n)|\le h_2(\rho)/\eps+1$ for all $y\in\F_2^n$.
\end{theorem}

\subsection{The algorithm in \texorpdfstring{\cite{OAI26}}{[OAI26]}}
We sketch the approach in \cite[Section~2]{OAI26}. Similar results were found by Anthropic \cite{Cla26}.

Over $\Z$, the number of common zeros of polynomials $P_1,\dots,P_M$ over $\F_2$ in $N$ variables is
\[
Z=\sum_{x\in\F_2^N}\prod_{i=1}^M\inparen{1-P_i(x)}.
\]
If the variables can be partitioned into small blocks so that each $P_i$ depends on only one block, then $Z$ is a product of small sums, and so it is easy to compute. In general there is no such partition. In \cite{OAI26}, each variable in each polynomial is replaced by a linear form whose coefficients are polynomials in a new variable $T$. This turns $Z$ into a polynomial $Z(T)$ with $Z(0)=Z$. At many other values of $T$, there is such a partition once a few linear combinations of the variables are fixed, and so the first few Taylor coefficients of $Z(T)$ there can be computed in the same way. By Hermite interpolation, these coefficients determine $Z(0)$. We only use the following two theorems.

\begin{theorem}[{\cite[Theorem~2.2]{OAI26}}]\label{thm:count}
Let $k\ge2$ and $c\ge1$ be fixed. For $N\ge20$ and $M\le cN$, let $P_1,\dots,P_M$ be polynomials over $\F_2$ in $N$ variables, each a sum of at most $(\log N)^c$ terms of degree at most $k$. There is an algorithm that, given $P_1,\dots,P_M$, can compute the number of common zeros of $P_1,\dots,P_M$ in $2^{O_{k,c}(\sigma(N))}$ time.
\end{theorem}

When every row of $H$ has $O(1)$ ones, each of the polynomials in Lemma~\ref{lem:distance} below depends on $O(1)$ variables. In this case, the main theorem in \cite{OAI26} gives a better bound.

\begin{theorem}[{\cite[Theorem~1.1]{OAI26}}]\label{thm:cnf}
Let $k\ge2$ and $c\ge1$ be fixed. For $N\ge20$, there is an algorithm that, given a $k$-CNF in $N$ variables with at most $cN$ clauses, can compute the number of points of $\F_2^N$ that satisfy it in $2^{O_{k,c}(N/\sqrt{\log N})}$ time.
\end{theorem}

In the proofs of Theorem~\ref{thm:main} for constant $s$ and Corollaries~\ref{cor:ldpc}, \ref{cor:decision} and~\ref{cor:search}, we only use whether these numbers are zero, and so the $2^{o(n)}$ time algorithm for 3-SAT in \cite{Cla26} also gives them in $2^{o(n)}$ time.

\section{Writing the distance with sparse polynomials}\label{sec:reduction}
\begin{lemma}\label{lem:distance}
Let $D\ge1$, and suppose that $\cC\le\F_2^n$ is the kernel of a matrix $H\in\F_2^{m\times n}$ with $m\le n$ whose rows have at most $D$ ones. Fix $y\in\F_2^n$ and an integer $w$ with $0\le w\le n$. Then there are $N\le3n$, $M\le m+3n$ and polynomials $P_1,\dots,P_M$ over $\F_2$ in the variables $x_1,\dots,x_n,u_1,\dots,u_{N-n}$ with the following properties. Each $P_j$ is a sum of at most $\max\{D,13\}$ terms of degree at most $2$, and depends on at most $\max\{D,4\}$ variables. The map $(x,u)\mapsto x$ is a bijection from the common zeros of $P_1,\dots,P_M$ to the codewords $c\in\cC$ with $\dist(c,y)=w$. Moreover, $P_1,\dots,P_M$ can be found in $\poly(n)$ time.
\end{lemma}

\begin{proof}
For $k\in[m]$, let $P_k:=\sum_iH_{ki}x_i$, so that $Hx=0$ if and only if $P_1,\dots,P_m$ vanish at $x$. Each of these polynomials has at most $D$ terms. It remains to write the condition $\dist(x,y)=w$.

Let $\ell:=\floor{\log_2 n}$. We use sets $S_0,\dots,S_{\ell+1}$ of polynomials, and we change them so that at every point $(x,u)$ where the polynomials that we add vanish, we have over $\Z$
\begin{equation}\label{eq:invariant}
\dist(x,y)=\sum_{j\ge0}2^j\sum_{g\in S_j}g.
\end{equation} Each element of $S_j$ is either $x_i+y_i$ for some $i$ or a new variable, and so it has at most $2$ terms and depends on one variable. At first, $S_0=\{x_1+y_1,\dots,x_n+y_n\}$ and $S_j=\emptyset$ for $j\ge1$.

We consider $j=0,1,\dots,\ell$ in this order, since for each $j$ we put elements into $S_{j+1}$. While $|S_j|\ge3$, we choose $g_1,g_2,g_3\in S_j$ and add new variables $v,v'$ and the polynomials
\[
v+g_1+g_2+g_3\qquad\text{and}\qquad v'+g_1g_2+g_2g_3+g_1g_3.
\]
We then replace $g_1,g_2,g_3$ by $v$ in $S_j$, and add $v'$ to $S_{j+1}$. If at this point $|S_j|=2$, we do the same with $g_3:=0$. Now $|S_j|\le1$. Since $v$ and $v'$ are new variables and we remove $g_1,g_2,g_3$ from the sets when we use them, different elements of the sets $S_j$ always depend on different variables.

Since a product of two elements of $S_j$ has at most $4$ terms, each new polynomial has at most $1+3\cdot4=13$ terms of degree at most $2$, and depends on at most $4$ variables. Each new variable $v$ appears in a polynomial $v+f$, where $f$ depends only on $x$ and on the variables introduced before $v$. Thus, for every $x\in\F_2^n$ there is exactly one $u$ so that all of the new polynomials vanish at $(x,u)$. For $g_1,g_2,g_3\in\bits$, we have over $\Z$
\[
g_1+g_2+g_3=\inparen{g_1+g_2+g_3\bmod 2}+2\inparen{g_1g_2+g_2g_3+g_1g_3\bmod 2}.
\]
Hence, at such a point $(x,u)$, our changes to the sets $S_j$ do not change the right side of \eqref{eq:invariant}. At first it is $\sum_i(x_i+y_i\bmod 2)=\dist(x,y)$, and so \eqref{eq:invariant} holds throughout.

Let $a_j$ be the size of $S_j$ when we consider $j$, so $a_0=n$. When we consider $j$, we add exactly $\floor{a_j/2}$ pairs of new variables, and for each pair we put one element into $S_{j+1}$. Thus $a_{j+1}=\floor{a_j/2}$, and so $a_j=\floor{n/2^j}$. In all, we add $\sum_{j\ge1}a_j\le n$ pairs, and so at most $2n$ new variables and $2n$ new polynomials. Since $a_j\ge1$ for $j\le\ell$ and $a_{\ell+1}=0$, at the end each $S_j$ with $j\le\ell$ has exactly one element $e_j$, and $S_{\ell+1}=\emptyset$. By \eqref{eq:invariant}, $\dist(x,y)=\sum_{j=0}^{\ell}2^je_j$.

Since $w\le n<2^{\ell+1}$, there are unique $w_0,\dots,w_\ell\in\bits$ with $w=\sum_{j=0}^{\ell}2^jw_j$, and so $\dist(x,y)=w$ if and only if $e_j+w_j=0$ for all $j\le\ell$. Finally, we add the $\ell+1$ polynomials $e_j+w_j$, each with at most $2$ terms. Then all of the polynomials vanish at $(x,u)$ exactly when $Hx=0$, $\dist(x,y)=w$ and $u$ is determined by $x$ as above. This gives the bijection. In all, $N\le3n$ and $M\le m+2n+\ell+1\le m+3n$, and we can find the polynomials in $\poly(n)$ time.
\end{proof}

\section{Proofs of \texorpdfstring{Theorem~\ref{thm:main} and Corollary~\ref{cor:ldpc}}{Theorem 1.1 and Corollary 1.2}}\label{sec:proofs}
\begin{proof}[Proof of Theorem~\ref{thm:main}]
We find the list one coordinate at a time. For $i\in\{0,\dots,n\}$ and $b\in\F_2^i$, let $A(b)$ be the number of codewords in $\L(y,r)$ whose first $i$ coordinates are $b$. For $w\le r$, let $A_w(b)$ be the number of codewords $c\in\cC$ with $\dist(c,y)=w$ whose first $i$ coordinates are $b$, so that $A(b)=\sum_{w=0}^{r}A_w(b)$.

Suppose first that every row of $H$ has at most $(\log n)^d$ ones. We apply Lemma~\ref{lem:distance} with $D=(\log n)^d$, and add the $i$ polynomials $x_j+b_j$ for $j\le i$. Then $A_w(b)$ is the number of common zeros of at most $m+3n+i\le5n\le5N$ polynomials in $N$ variables, where $n\le N\le3n$. For large enough $n$, we have $N\ge20$, and each of these polynomials has at most $\max\{(\log n)^d,13\}\le(\log N)^{d+1}$ terms of degree at most $2$. By Theorem~\ref{thm:count} with $k=2$ and $c=\max\{5,d+1\}$, we can compute $A_w(b)$ in $2^{O_d(\sigma(n))}$ time, since $N\le3n$. Hence we can compute $A(b)$ in $(n+1)\cdot2^{O_d(\sigma(n))}$ time.

Now suppose that every row of $H$ has at most $s$ ones. We apply Lemma~\ref{lem:distance} with $D=s$ and add the polynomials $x_j+b_j$ as above. Now each polynomial depends on at most $k:=\max\{s,4\}$ variables. A polynomial $P$ that depends only on the variables in $J$ vanishes at a point $z$ exactly when $z|_J\ne a$ for every $a\in\F_2^J$ with $P(a)=1$. There are at most $2^k$ such $a$, and each condition $z|_J\ne a$ is a clause. Thus, $A_w(b)$ is the number of points that satisfy a $k$-CNF in $N$ variables with at most $5\cdot2^kN$ clauses. By Theorem~\ref{thm:cnf}, we can compute it in $2^{O_s(n/\sqrt{\log n})}$ time, and so we can compute $A(b)$ in $(n+1)\cdot2^{O_s(n/\sqrt{\log n})}$ time.

It remains to find the list. Let $B_0:=\{\emptyset\}$, and for $i=1,\dots,n$ let $B_i$ be the set of $(b,\beta)$ with $b\in B_{i-1}$, $\beta\in\F_2$ and $A(b,\beta)>0$. For $i\ge1$, by induction on $i$, $B_i$ is the set of $b\in\F_2^i$ with $A(b)>0$. In particular, $|B_i|\le|\L(y,r)|$ for $i\ge1$ and $B_n=\L(y,r)$. To find $B_i$ from $B_{i-1}$, we compute $A$ exactly $2|B_{i-1}|$ times, and so in all we compute $A$ at most $2n(|\L(y,r)|+1)$ times. Hence the time is at most
\[
2n\inparen{|\L(y,r)|+1}\cdot(n+1)\cdot2^{O_d(\sigma(n))}\le\inparen{|\L(y,r)|+1}\cdot2^{O_d(\sigma(n))},
\]
and in the same way it is at most $\inparen{|\L(y,r)|+1}\cdot2^{O_s(n/\sqrt{\log n})}$ when every row of $H$ has at most $s$ ones.
\end{proof}

\begin{proof}[Proof of Corollary~\ref{cor:ldpc}]
By Theorem~\ref{thm:ldpc}, with probability $1-o(1)$ every list $\L(y,\rho n)$ of $\cC$ has size at most $h_2(\rho)/\eps+1$. Every row of $H$ has $s$ ones, and $H$ has at most $n$ rows. By Theorem~\ref{thm:main} with $r=\floor{\rho n}$, we can find $\L(y,\rho n)$ in $\inparen{|\L(y,\rho n)|+1}\cdot2^{O_s(n/\sqrt{\log n})}$ time. Since the lists have size $O_{\rho,\eps}(1)$, this is $2^{O_s(n/\sqrt{\log n})}$.
\end{proof}

\section{Consequences for cryptography}\label{sec:crypto}
\subsection{Counting without the list}
In the proof of Theorem~\ref{thm:main}, the factor $|\L(y,r)|+1$ comes from finding the list one coordinate at a time. If we only count the codewords, there is no such factor.

\begin{theorem}\label{thm:count-dist}
Let $s,d\ge1$ be constants, and suppose that $\cC\le\F_2^n$ is the kernel of a matrix $H\in\F_2^{m\times n}$ with $m\le n$. There is an algorithm that, given $H$ and $y\in\F_2^n$, can find the number of codewords $c\in\cC$ with $\dist(c,y)=w$ for every $w\le n$, and in particular $\dist(y,\cC)$. If every row of $H$ has at most $s$ ones, the algorithm runs in $2^{O_s(n/\sqrt{\log n})}$ time. If every row of $H$ has at most $(\log n)^d$ ones, it runs in $2^{O_d(\sigma(n))}$ time.
\end{theorem}

\begin{proof}
Fix $w$. By Lemma~\ref{lem:distance}, the number of codewords at distance $w$ from $y$ is the number of common zeros of at most $m+3n$ polynomials in $N\le3n$ variables. As in the proof of Theorem~\ref{thm:main}, we can find this number in $2^{O_s(n/\sqrt{\log n})}$ time when every row of $H$ has at most $s$ ones, and in $2^{O_d(\sigma(n))}$ time when every row has at most $(\log n)^d$ ones. There are $n+1$ values of $w$, and $\dist(y,\cC)$ is the least $w$ for which this number is nonzero.
\end{proof}

With $y=0$, this gives the weight distribution and the minimum distance of $\cC$.

\subsection{Sparse generator matrices}
In Lemma~\ref{lem:distance}, the parity checks are used only to write the condition $x\in\cC$ with sparse polynomials. When $\cC$ is the image of a sparse matrix, we can also write this condition with sparse polynomials and $k$ new variables.

\begin{lemma}\label{lem:generator}
Let $D\ge1$, and suppose that $\cC\le\F_2^n$ is the image of a matrix $A\in\F_2^{n\times k}$ with $k\le n$ whose rows have at most $D$ ones. Fix $y\in\F_2^n$ and an integer $w$ with $0\le w\le n$. Then there are $N\le4n$, $M\le4n$ and polynomials $P_1,\dots,P_M$ over $\F_2$ in the variables $x_1,\dots,x_n,u_1,\dots,u_k,v_1,\dots,v_{N-n-k}$ with the following properties. Each $P_j$ is a sum of at most $\max\{D+1,13\}$ terms of degree at most $2$, and depends on at most $\max\{D+1,4\}$ variables. The map $(x,u,v)\mapsto x$ sends the common zeros of $P_1,\dots,P_M$ onto the codewords $c\in\cC$ with $\dist(c,y)=w$, and every such codeword has exactly $2^{k-\operatorname{rank}A}$ preimages. Moreover, $P_1,\dots,P_M$ can be found in $\poly(n)$ time.
\end{lemma}

\begin{proof}
For $i\in[n]$, let $Q_i:=x_i+\sum_jA_{ij}u_j$, so that $Q_1,\dots,Q_n$ vanish at $(x,u)$ if and only if $x=Au$. Each of these polynomials has at most $D+1$ terms of degree $1$, and depends on at most $D+1$ variables. It remains to write the condition $\dist(x,y)=w$, and for this we add the polynomials in the proof of Lemma~\ref{lem:distance}. They depend only on $x$ and on at most $2n$ new variables $v$. For every $x$ with $\dist(x,y)=w$ there is exactly one $v$ at which they all vanish, and for other $x$ there is none. Thus, the common zeros are the points $(x,u,v)$ with $x=Au$, $\dist(x,y)=w$ and $v$ determined by $x$ as above. The preimages of a codeword $c$ are the points $(c,u,v)$ with $Au=c$, and these $u$ form a coset of the kernel of $A$. In all, $N\le3n+k\le4n$ and $M\le n+2n+\ell+1\le4n$.
\end{proof}

\begin{theorem}\label{thm:generator}
Suppose that $\cC\le\F_2^n$ is the image of a matrix $A\in\F_2^{n\times k}$ with $k\le n$. Then Theorems~\ref{thm:main} and~\ref{thm:count-dist} hold for $\cC$, with $A$ given in place of $H$.
\end{theorem}

\begin{proof}
We follow the proofs of Theorems~\ref{thm:main} and~\ref{thm:count-dist} with Lemma~\ref{lem:generator} in place of Lemma~\ref{lem:distance}, and with $D=s$ or $D=(\log n)^d$. Every number that we compute is now $2^{k-\operatorname{rank}A}$ times the number of codewords, and we can find $\operatorname{rank}A$ by Gaussian elimination. In the proof of Theorem~\ref{thm:main} we use only whether these numbers are $0$, and so that proof is unchanged. Now there are at most $4n+i\le5N$ polynomials in $N\le4n$ variables. By Theorems~\ref{thm:count} and~\ref{thm:cnf}, we can compute these numbers as before.
\end{proof}

\subsection{Decision problems}
\begin{proof}[Proof of Corollary~\ref{cor:decision}]
By Theorems~\ref{thm:count-dist} and~\ref{thm:generator}, we can find $\dist(y,\cC)$ in $2^{O_s(n/\sqrt{\log n})}$ time. Since $\cC$ has at most $2^{Rn}$ codewords and the ball of radius $pn$ around each of them has at most $2^{h_2(p)n}$ points, by a union bound a uniform $y$ is within distance $pn$ of $\cC$ with probability at most $2^{(R+h_2(p)-1)n}$.
\end{proof}

In the decision version of sparse LPN, we are given a matrix $A\in\F_2^{n\times k}$ whose rows have $s$ ones and a word $y\in\F_2^n$, and we must distinguish whether $y=Au+e$ for a uniform $u\in\F_2^k$ and a word $e\in\F_2^n$ of weight $\floor{pn}$, or $y$ is uniform. By Corollary~\ref{cor:decision}, when $k\le Rn$ for a constant $R<1-h_2(p)$, we can determine whether $y$ is within distance $pn$ of the image of $A$ in $2^{O_s(n/\sqrt{\log n})}$ time. We are always correct when $y=Au+e$, and with probability $1-2^{-\Omega(n)}$ when $y$ is uniform. The same holds when the coordinates of $e$ are independent and each is $1$ with probability $q<p$ for a constant $q$, since $e$ then has weight at most $pn$ with probability $1-2^{-\Omega(n)}$. When $n>k/R$, we keep only $\ceil{k/R}$ of the $n$ coordinates, chosen uniformly at random, and for a constant $p'>p$ with $R<1-h_2(p')$ the noise on these has weight at most $p'\ceil{k/R}$ with probability $1-2^{-\Omega(k)}$. Thus, for any $n\ge k/R$ we can distinguish the two cases in $O_s(n)+2^{O_{s,R}(k/\sqrt{\log k})}$ time.

In the decision version of syndrome decoding of LDPC codes, we are given a matrix $H\in\F_2^{m\times n}$ with $m\le n$ whose rows have $s$ ones and a word $z\in\F_2^m$, and we must distinguish whether $z=He$ for a word $e\in\F_2^n$ of weight $\floor{pn}$, or $z$ is uniform. If $z$ is not in the image of $H$, then $z$ is uniform. Otherwise we take any $y_0$ with $Hy_0=z$, and the words $e$ with $He=z$ are $y_0+c$ for $c$ in the kernel $\cC$ of $H$, so that $z=He$ for some $e$ of weight at most $pn$ exactly when $\dist(y_0,\cC)\le pn$. Since $\dist(y_0,\cC)$ depends only on the coset $y_0+\cC$, and this coset is uniform when $z$ is uniform, by Corollary~\ref{cor:decision} we can distinguish the two cases in $2^{O_s(n/\sqrt{\log n})}$ time when $\cC$ has dimension at most $Rn$.

\subsection{Search problems}
By Theorems~\ref{thm:main} and~\ref{thm:generator}, we can also find the codewords within distance $pn$. For syndrome decoding and sparse LPN this gives the following.

\begin{corollary}\label{cor:search}
Let $s\ge1$ be a constant. There is an algorithm that, given a matrix $H\in\F_2^{m\times n}$ with $m\le n$ whose rows have at most $s$ ones, a word $z\in\F_2^m$ and $t\le n$, can find $E:=\inset{e\in\F_2^n\suchthat He=z,\ \wt{e}\le t}$ in $\inparen{|E|+1}\cdot2^{O_s(n/\sqrt{\log n})}$ time, and an algorithm that, given a matrix $A\in\F_2^{n\times k}$ with $k\le n$ whose rows have at most $s$ ones, $y\in\F_2^n$ and $t\le n$, can find $\L(y,t)$ in $\inparen{|\L(y,t)|+1}\cdot2^{O_s(n/\sqrt{\log n})}$ time. If $E$ or $\L(y,t)$ is nonempty, one of its elements can be found in $2^{O_s(n/\sqrt{\log n})}$ time.
\end{corollary}

\begin{proof}
If $z$ is not in the image of $H$, then $E$ is empty. Otherwise we find some $y_0$ with $Hy_0=z$ by Gaussian elimination, and then $e\mapsto y_0+e$ is a bijection from $E$ to $\L(y_0,t)$. By Theorem~\ref{thm:main}, we can find $\L(y_0,t)$, and so $E$. The second claim is Theorem~\ref{thm:generator} with $r=t$. To find one element, at each step of the proof of Theorem~\ref{thm:main} we keep only one $b$ with $A(b)>0$, and for a codeword $c$ in the image of $A$ we find $u'$ with $Au'=c$ by Gaussian elimination.
\end{proof}

\subsection{Dual distance}
The hardness of sparse LPN is often argued from the dual distance of $A$, the least weight of a nonzero $v$ with $v^\top A=0$, together with the heuristic that a code with a large dual distance is as hard to decode as a random one unless it is algebraic \cite{BCMRS25}. In Corollary~\ref{cor:decision} the dual distance of $A$ can be linear, and so a large dual distance does not imply exponential hardness.

\bibliographystyle{alpha}
\bibliography{refs}

@article{MRRSW,
  author  = {Jonathan Mosheiff and Nicolas Resch and Noga Ron-Zewi and
             Shashwat Silas and Mary Wootters},
  title   = {Low-Density Parity-Check Codes Achieve List-Decoding Capacity},
  journal = {{SIAM} Journal on Computing},
  volume  = {53},
  number  = {6},
  pages   = {FOCS20-38--FOCS20-73},
  doi     = {10.1137/20M1365934},
  year    = {2024},
  note    = {Preliminary version in FOCS 2020},
}

@misc{Sil26,
  author        = {Shashwat Silas},
  title         = {The list size of random linear and {LDPC} codes at capacity},
  year          = {2026},
  howpublished  = {arXiv:2609.06570v2},
}

@misc{OAI26,
  author        = {{OpenAI}},
  title         = {The Exponential Time Hypothesis is False},
  year          = {2026},
  howpublished  = {OpenAI Math Release preprint.
                   \url{https://github.com/openai/math/blob/main/preprints/The-Exponential-Time-Hypothesis-is-False-October-25-2026/paper.pdf}},
}

@article{ZP81,
  author  = {Victor V. Zyablov and Mark S. Pinsker},
  title   = {List cascade decoding},
  journal = {Problemy Peredachi Informatsii},
  volume  = {17},
  number  = {4},
  pages   = {29--33},
  year    = {1981},
}

@article{GHK11,
  author  = {Venkatesan Guruswami and Johan H{\aa}stad and Swastik Kopparty},
  title   = {On the List-Decodability of Random Linear Codes},
  journal = {{IEEE} Transactions on Information Theory},
  volume  = {57},
  number  = {2},
  pages   = {718--725},
  year    = {2011},
}

@inproceedings{GR08,
  author    = {Venkatesan Guruswami and Atri Rudra},
  title     = {Concatenated Codes Can Achieve List-Decoding Capacity},
  booktitle = {Proceedings of the 19th Annual {ACM-SIAM} Symposium on Discrete
               Algorithms ({SODA})},
  pages     = {258--267},
  year      = {2008},
}

@article{Gal62,
  author  = {Robert G. Gallager},
  title   = {Low-density parity-check codes},
  journal = {IRE Transactions on Information Theory},
  volume  = {8},
  number  = {1},
  pages   = {21--28},
  year    = {1962}
}

@article{GR08b,
  author  = {Venkatesan Guruswami and Atri Rudra},
  title   = {Explicit Codes Achieving List Decoding Capacity: Error-Correction
             with Optimal Redundancy},
  journal = {{IEEE} Transactions on Information Theory},
  volume  = {54},
  number  = {1},
  pages   = {135--150},
  year    = {2008},
}

@article{GR09,
  author  = {Venkatesan Guruswami and Atri Rudra},
  title   = {Better Binary List Decodable Codes Via Multilevel Concatenation},
  journal = {{IEEE} Transactions on Information Theory},
  volume  = {55},
  number  = {1},
  pages   = {19--26},
  year    = {2009},
}

@misc{BCPZZ26,
  author        = {Joshua Brakensiek and Yeyuan Chen and Aaron Putterman and
                   Zihan Zhang and Kai Zhe Zheng},
  title         = {Algorithmic List Decoding of {Reed}--{Solomon} Codes up to Capacity},
  year          = {2026},
  howpublished  = {arXiv:2609.08005; Electronic Colloquium on Computational Complexity, {TR26}-164},
}

@misc{Jer26,
  author        = {Fernando Granha Jeronimo},
  title         = {Algorithmic List Decoding at Capacity and Optimal Proximity Gaps for {Reed}--{Solomon} Codes},
  year          = {2026},
  howpublished  = {arXiv:2609.05870; Electronic Colloquium on Computational Complexity, TR26-169},
}

@article{Elias57,
  author  = {Peter Elias},
  title   = {List decoding for noisy channels},
  journal = {Wescon Convention Record, Part 2},
  pages   = {94--104},
  year    = {1957},
}

@article{Wozencraft58,
  author  = {Jack Wozencraft},
  title   = {List Decoding},
  journal = {Quarterly Progress Report, Research Laboratory of Electronics, MIT},
  volume  = {48},
  pages   = {90--95},
  year    = {1958},
}

@inproceedings{GM22,
  author    = {Venkatesan Guruswami and Jonathan Mosheiff},
  title     = {Punctured low-bias codes behave like random linear codes},
  booktitle = {63rd IEEE Annual Symposium on Foundations of Computer Science (FOCS)},
  pages     = {36--45},
  year      = {2022}
}

@article{Gur06,
  author  = {Venkatesan Guruswami},
  title   = {Algorithmic results in list decoding},
  journal = {Foundations and Trends in Theoretical Computer Science},
  volume  = {2},
  number  = {2},
  pages   = {107--195},
  year    = {2006}
}

@article{Elias91,
  author  = {Peter Elias},
  title   = {Error-correcting codes for list decoding},
  journal = {IEEE Transactions on Information Theory},
  volume  = {37},
  number  = {1},
  pages   = {5--12},
  year    = {1991}
}

@article{GHSZ02,
  author  = {Venkatesan Guruswami and Johan H{\aa}stad and Madhu Sudan and David Zuckerman},
  title   = {Combinatorial bounds for list decoding},
  journal = {IEEE Transactions on Information Theory},
  volume  = {48},
  number  = {5},
  pages   = {1021--1034},
  year    = {2002}
}

@inproceedings{LW18,
  author    = {Ray Li and Mary Wootters},
  title     = {Improved list-decodability of random linear binary codes},
  booktitle = {Approximation, Randomization, and Combinatorial Optimization. Algorithms and Techniques (APPROX/RANDOM)},
  year      = {2018}
}

@inproceedings{GLMRSW20,
  title     = {Bounds for list-decoding and list-recovery of random linear codes},
  author    = {Venkatesan Guruswami and Ray Li and Jonathan Mosheiff and Nicolas Resch and Shashwat Silas and Mary Wootters},
  booktitle = {Approximation, Randomization, and Combinatorial Optimization. Algorithms and Techniques (APPROX/RANDOM)},
  year      = {2020}
}

@article{Sud97,
  author  = {Madhu Sudan},
  title   = {Decoding of {Reed} {Solomon} codes beyond the error-correction bound},
  journal = {Journal of Complexity},
  volume  = {13},
  number  = {1},
  pages   = {180--193},
  year    = {1997}
}

@article{GS99,
  author  = {Venkatesan Guruswami and Madhu Sudan},
  title   = {Improved decoding of {Reed}--{Solomon} and algebraic-geometry codes},
  journal = {IEEE Transactions on Information Theory},
  volume  = {45},
  number  = {6},
  pages   = {1757--1767},
  year    = {1999}
}

@inproceedings{PV05,
  author    = {Farzad Parvaresh and Alexander Vardy},
  title     = {Correcting errors beyond the {Guruswami}--{Sudan} radius in polynomial time},
  booktitle = {46th IEEE Annual Symposium on Foundations of Computer Science (FOCS)},
  year      = {2005}
}

@inproceedings{BGM23,
  author    = {Joshua Brakensiek and Sivakanth Gopi and Visu Makam},
  title     = {Generic {Reed}--{Solomon} codes achieve list-decoding capacity},
  booktitle = {55th Annual ACM Symposium on Theory of Computing (STOC)},
  year      = {2023}
}

@inproceedings{GZ23,
  author    = {Zeyu Guo and Zihan Zhang},
  title     = {Randomly punctured {Reed}--{Solomon} codes achieve the list decoding capacity over polynomial-size alphabets},
  booktitle = {64th IEEE Annual Symposium on Foundations of Computer Science (FOCS)},
  year      = {2023}
}

@inproceedings{AGL24,
  author    = {Omar Alrabiah and Venkatesan Guruswami and Ray Li},
  title     = {Randomly punctured {Reed}--{Solomon} codes achieve list-decoding capacity over linear-sized fields},
  booktitle = {56th Annual ACM Symposium on Theory of Computing (STOC)},
  year      = {2024}
}

@article{SS96,
  author  = {Michael Sipser and Daniel A. Spielman},
  title   = {Expander codes},
  journal = {IEEE Transactions on Information Theory},
  volume  = {42},
  number  = {6},
  pages   = {1710--1722},
  year    = {1996}
}

@article{Zem01,
  author  = {Gilles Z{\'e}mor},
  title   = {On expander codes},
  journal = {IEEE Transactions on Information Theory},
  volume  = {47},
  number  = {2},
  pages   = {835--837},
  year    = {2001}
}

@misc{Cla26,
  author       = {{Claude (Anthropic)}},
  title        = {A $2^{o(n)}$ time algorithm for {3-SAT}},
  howpublished = {Preprint, October 26. \url{https://github.com/anthropics/formal-math/blob/16a5ce41304fcdaea4e0be7c132e1c361dc26da5/eth/paper.pdf}},
  year         = {2026}
}

@article{ZP75,
  author  = {Victor V. Zyablov and Mark S. Pinsker},
  title   = {Estimation of the error-correction complexity for {Gallager} low-density codes},
  journal = {Problems of Information Transmission},
  volume  = {11},
  number  = {1},
  pages   = {18--28},
  year    = {1975}
}

@inproceedings{Ale03,
  author    = {Michael Alekhnovich},
  title     = {More on average case vs approximation complexity},
  booktitle = {44th IEEE Annual Symposium on Foundations of Computer Science (FOCS)},
  pages     = {298--307},
  year      = {2003}
}

@inproceedings{ABW10,
  author    = {Benny Applebaum and Boaz Barak and Avi Wigderson},
  title     = {Public-key cryptography from different assumptions},
  booktitle = {42nd Annual ACM Symposium on Theory of Computing (STOC)},
  pages     = {171--180},
  year      = {2010}
}

@inproceedings{BCMRS25,
  author    = {Lennart Braun and Geoffroy Couteau and Kelsey Melissaris and Mahshid Riahinia and Elahe Sadeghi},
  title     = {Fast pseudorandom correlation functions from sparse {LPN}},
  booktitle = {Advances in Cryptology -- ASIACRYPT 2025},
  year      = {2025},
  note      = {Cryptology ePrint Archive, Report 2025/1644}
}

@techreport{McE78,
  author      = {Robert J. McEliece},
  title       = {A public-key cryptosystem based on algebraic coding theory},
  institution = {Jet Propulsion Laboratory},
  type        = {DSN Progress Report},
  number      = {42--44},
  pages       = {114--116},
  year        = {1978}
}

@misc{Bha26,
  author = {Deep Bhattacharjee},
  title = {Subexponential weighted counting and exact optimisation},
  howpublished = {Hexagon preprint 2610.00594. \url{https://hexagonmath.org/2610.00594v1}},
  year = {2026}
}

\end{document}